\documentclass[onecolumn,notitlepage,11pt,superscriptaddress,longbibliography]{revtex4-2}

\usepackage[utf8]{inputenc}
\usepackage[T1]{fontenc}
\usepackage{amsmath,amssymb,amsthm,bm}
\usepackage{graphicx}
\usepackage{booktabs}
\usepackage{comment}
\usepackage[colorlinks=true,linkcolor=blue,citecolor=blue,urlcolor=blue]{hyperref}

\newtheorem{proposition}{Proposition}
\newtheorem{corollary}{Corollary}
\theoremstyle{remark}
\newtheorem{remark}{Remark}

\begin{document}

\title{Correlated $3\times 3$ random-matrix models with exact consecutive-gap ratio distributions}

\author{Gerson C. Duarte-Filho}
\email{gcdf@ufs.br}
\affiliation{Departamento de F\'isica, Universidade Federal de Sergipe, 49100-000, S\~ao Crist\'ov\~ao, SE, Brazil}

\date{\today}


\begin{abstract}
We introduce 
an
algebraic framework for constructing $3\times 3$ correlated random-matrix ensembles whose consecutive-gap 
ratio distribution 
reproduces any prescribed target density on $(0,1]$, including the classical $3\times 3$ Wigner--Dyson 
surmises 
and 
interpolating 
surmises
describing the Poisson-to-Wigner--Dyson 
crossovers.
By reducing the traceless part 
$\tilde{\mathcal{M}}$ 
of a $3\times 3$ matrix to its two independent similarity invariants 
$\mathrm{Tr}(\tilde{\mathcal{M}}^2)$
and 
$\det(\tilde{\mathcal{M}})$,
we show that the 
consecutive-gap ratio
is in exact bijection with a single dimensionless cubic invariant
$\chi(\tilde{\mathcal{M}})$.
Under this mapping, the $3\times 3$ Wigner--Dyson family transforms into a symmetric Beta distribution; 
in particular, the Gaussian orthogonal ensemble 
corresponds to a uniformly distributed invariant, 
while the Gaussian unitary ensemble 
yields the Wigner semicircle law. Exploiting the invariant constraint $\chi(\tilde{\mathcal{M}}) = \chi$, we construct three explicit families of correlated $3\times 3$ random matrices---real symmetric tridiagonal chains (Class~I), Hermitian three-site rings threaded by a random magnetic flux (Class~II), and real asymmetric or complex non-Hermitian ensembles with strictly real spectra (Class~III)---and prove that the spectral-degeneracy boundaries $|\chi|=1$ act as 
diagonalizable degeneracies
in Classes~I and~II but as defective second-order exceptional points 
in Class~III. Large-scale numerical simulations over $N = 10^6$ realizations confirm all analytical predictions to machine precision. 
Our results extend recent $2\times 2$ correlated constructions for Brody spacing statistics to the $3\times 3$ consecutive-gap ratio setting, showing that at the three-level scale neither statistical independence, Gaussianity, nor Hermiticity is required to realize classical Wigner--Dyson surmises or intermediate crossover distributions.
\end{abstract}

\keywords{random matrix theory, consecutive-gap ratios, correlated random matrices, non-Hermitian matrices, exceptional points, intermediate spectral statistics}

\maketitle

\section{Introduction}
\label{sec:intro}

The consecutive-gap ratio distribution,
introduced by Oganesyan and Huse~\cite{Oganesyan2007} and formulated analytically via small-matrix Wigner-like surmises by Atas \textit{et al.}~\cite{Atas2013,Atas2013JPA}, has become a standard spectral diagnostic in quantum chaos, disordered many-body systems, and complex networks~\cite{Sierant2025,Morningstar2022,Giraud2022}. 
Given ordered real eigenvalues $\lambda_1 \le \lambda_2 \le \cdots \le \lambda_N$ with nearest-neighbor spacings $s_n = \lambda_{n+1} - \lambda_n$, the consecutive ratios $\tilde{r}_n = s_n/s_{n+1} \in [0,\infty)$ and their folded counterparts $r_n = \min(\tilde{r}_n, 1/\tilde{r}_n) \in [0,1]$ are invariant under local rescalings of the energy axis, thereby eliminating the need for spectral unfolding~\cite{Mehta2004,Haake2010}.

To describe intermediate spectral statistics interpolating between uncorrelated Poisson spectra and the classical Wigner--Dyson universality classes across finite-size crossovers, several phenomenological and semi-analytical distributions for $P(r)$ have been proposed~\cite{Chavda2014,Buijsman2019,Corps2020,Sierant2020,DuarteFilho2025}. In particular, extending the three-level 
joint spacing distribution of Atas \textit{et al.}~\cite{Atas2013} with a power-law-deformed exponential weight inspired by the many-body plasma model~\cite{Serbyn2016} leads to the compact two-parameter surmise~\cite{DuarteFilho2025}
\begin{equation}
    P_{\beta,\gamma}(r) = Z_{\beta,\gamma}^{-1}\, \frac{r^\beta (1+r)^\beta}{\left[1 + r^{2-\gamma} + (1+r)^{2-\gamma}\right]^{\frac{3\beta+2}{2-\gamma}}},
    \label{eq:P_beta_gamma}
\end{equation}
where $\beta \ge 0$ governs short-range level repulsion ($P_{\beta,\gamma}(r) \propto r^\beta$ as $r \to 0$), $\gamma < 2$ acts as an effective spectral deformation parameter, and $Z_{\beta,\gamma}$ ensures normalization on the folded domain $r \in [0,1]$ (or on the unfolded domain $\tilde{r} \in (0,\infty)$ with $Z_{\beta,\gamma}$ doubled).
Setting $\gamma = 0$ with $\beta \in \{1, 2, 4\}$ recovers the exact $3\times 3$ Wigner--Dyson surmises of Ref.~\cite{Atas2013} for the Gaussian orthogonal (GOE), unitary (GUE), and symplectic (GSE) ensembles, whereas $(\beta, \gamma) = (0, 1)$ yields the exact uncorrelated Poisson distribution $P_{0,1}(r) = 2/(1+r)^2$.

A closely analogous situation persisted for decades in the study of nearest-neighbor level spacings $s$: Brody's one-parameter distribution~\cite{Brody1973}, $P_B(s; q) = \alpha(q+1)s^q \exp(-\alpha s^{q+1})$ with $q \in [0, 1]$ and $\alpha = \bigl[\Gamma\!\left(\frac{q+2}{q+1}\right)\bigr]^{q+1}$ (fixing unit mean), was universally regarded as a purely phenomenological ansatz lacking an underlying random-matrix ensemble~\cite{Nieminen2017}. Recently, however, Sakhr~\cite{Sakhr2025} resolved this existence question in dimension $N = 2$ by constructing a broad class of $2\times 2$ correlated random-matrix models whose exact mean-scaled spacing distribution is $P_B(z; q)$ (with $z = s/\langle s \rangle$).
Building on earlier observations that low-dimensional non-Hermitian or correlated ensembles can uphold Wigner-like spacing statistics without classical symmetry or independence assumptions~\cite{Ahmed2003,Grossmann2007,Shukla2005,Shukla2015}, Sakhr showed that imposing an algebraic constraint on the quadratic discriminant of a $2\times 2$ matrix---
forcing it to be proportional to the square of $Y^{1/(q+1)}$ (where $Y$ is an exponential random variable, so that $Y^{1/(q+1)}$ follows a Weibull/Brody law)
---suffices to generate exact Brody spacing statistics across real symmetric, real asymmetric, and complex non-Hermitian ensembles~\cite{Sakhr2025}.

It is therefore natural to ask whether an analogous algebraic construction can be formulated in dimension $N = 3$ to realize exact consecutive-gap ratio distributions $P(r)$, including both the classical Wigner--Dyson surmises and the interpolating families 
such as
$P_{\beta,\gamma}(r)$. Three structural obstructions prevent a direct transcription of the $2\times 2$ method:
\begin{enumerate}
    \item \emph{Realization-wise scale invariance:} While the mean-scaled spacing $z = s/\langle s \rangle$ in Ref.~\cite{Sakhr2025} is invariant only under ensemble-wide deterministic rescalings---so that a realization-dependent random scale factor $Y^{1/(q+1)}$ multiplying the traceless matrix directly imprints the Brody law onto $z$---the consecutive ratio $R \equiv \tilde{r}_1 = s_1/s_2$ is homogeneous of degree zero \emph{within each individual realization}. Consequently, any overall random prefactor $W > 0$ multiplying $\tilde{\mathcal{M}}$ cancels identically from $R$, and the target statistics must instead be encoded in a dimensionless shape invariant.
    \item \emph{Inadequacy of the cubic discriminant:} For the traceless part $\tilde{\mathcal{M}} = \mathcal{M} - \frac{1}{3}\mathrm{Tr}(\mathcal{M})\mathbb{I}_3$, the cubic discriminant $\Delta_3 = [s_1 s_2 (s_1 + s_2)]^2$ carries the global energy scale; even after removing this scale, its symmetry under $s_1 \leftrightarrow s_2$ makes it invariant under $R \leftrightarrow 1/R$, so it determines at most the folded ratio $r = \min(R, 1/R)$ and cannot uniquely specify the unfolded ratio $R \in (0,\infty)$.
    \item \emph{Absence of an elementary closed-form inverse cumulative distribution function:} Unlike the Weibull (Brody) distribution---whose elementary inverse cumulative distribution function (CDF) allows the spacing to be written directly as a power $Y^{1/(q+1)}$ of an exponential random variable $Y$---the CDF of $P_{\beta,\gamma}(r)$ for generic $(\beta,\gamma)$ cannot be inverted in terms of elementary functions, precluding an analogous elementary representation for $R$.
\end{enumerate}

In this paper, we overcome these obstructions by shifting the algebraic constraint from the discriminant to the unique dimensionless ratio of the two similarity invariants of a traceless $3\times 3$ matrix.
We prove that the unfolded consecutive-gap ratio $R = s_1/s_2 \in (0,\infty)$ is in exact, strictly decreasing bijection with the dimensionless cubic invariant
\begin{equation}
    \chi(\tilde{\mathcal{M}}) \equiv \sqrt{54}\,\frac{\det(\tilde{\mathcal{M}})}{\left[\mathrm{Tr}(\tilde{\mathcal{M}}^2)\right]^{3/2}} \in (-1, 1).
    \label{eq:chi_intro}
\end{equation}

Under
this change of variables, the entire $3\times 3$ Wigner--Dyson family ($\gamma = 0$) maps onto a symmetric Beta distribution on $(-1,1)$---reducing to a uniform distribution for GOE ($\beta=1$) and the Wigner semicircle law for GUE ($\beta=2$)---while $P_{\beta,\gamma}(r)$ acquires a clean factorized density. Building on the invariant constraint $\chi(\tilde{\mathcal{M}}) = \chi$, we construct three explicit, non-trivial families of correlated $3\times 3$ random matrices (real symmetric tridiagonal, Hermitian cyclic with random Peierls flux, and real asymmetric or complex non-Hermitian), analyze the contrasting nature of their spectral degeneracies at $|\chi| = 1$ 
(conventional degeneracies versus second-order exceptional points), and verify all exact results numerically over $N = 10^6$ realizations.

The remainder of the paper is organized as follows. In section~\ref{sec:invariant}, we establish the bijection between $R$ and $\chi$ and derive the exact probability densities $f_\chi(\chi)$ for Wigner--Dyson and $P_{\beta,\gamma}(r)$ ensembles. In section~\ref{sec:classes}, we construct Classes~I, II, and~III (with three non-Hermitian sub-classes III-A, III-B, and III-C) and analyze their boundary behavior at $|\chi| = 1$. Section~\ref{sec:numerics} presents large-scale numerical verifications, including goodness-of-fit diagnostics and the finite-precision scaling signature of exceptional points. Section~\ref{sec:discussion} summarizes our conclusions and describes future directions.

\section{The dimensionless cubic invariant $\chi$ and consecutive-gap ratio statistics}
\label{sec:invariant}

\subsection{Bijection between the consecutive-gap ratio $R$ and the invariant $\chi$}
\label{sec:bijection}

Consider an arbitrary $3\times 3$ matrix $\mathcal{M}$ with real eigenvalues $\lambda_1 \le \lambda_2 \le \lambda_3$. In this three-level setting,
we denote the single unfolded consecutive-gap ratio simply by $R \equiv \tilde{r}_1 = s_1/s_2 = (\lambda_2 - \lambda_1)/(\lambda_3 - \lambda_2)$ and its folded counterpart by $r = \min(R, 1/R) \in [0,1]$. Since $R$ is invariant under spectral translations $\mathcal{M} \mapsto \mathcal{M} + a\mathbb{I}_3$ ($a \in \mathbb{R}$), we subtract the spectral mean $\bar{\lambda} = \frac{1}{3}\mathrm{Tr}(\mathcal{M})$ and work with the traceless matrix
\begin{equation}
    \tilde{\mathcal{M}} \equiv \mathcal{M} - \frac{1}{3}\mathrm{Tr}(\mathcal{M})\,\mathbb{I}_3,
    \label{eq:traceless}
\end{equation}
whose eigenvalues $\tilde{\lambda}_k = \lambda_k - \bar{\lambda}$ satisfy $\tilde{\lambda}_1 + \tilde{\lambda}_2 + \tilde{\lambda}_3 = 0$. The characteristic polynomial of $\tilde{\mathcal{M}}$ takes the depressed cubic form
\begin{equation}
    \det(\tilde{\lambda}\mathbb{I}_3 - \tilde{\mathcal{M}}) = \tilde{\lambda}^3 - \frac{I_2}{2}\tilde{\lambda} - I_3 = 0,
    \label{eq:depressed_cubic}
\end{equation}
where
\begin{equation}
    I_2 \equiv \mathrm{Tr}(\tilde{\mathcal{M}}^2) = \tilde{\lambda}_1^2 + \tilde{\lambda}_2^2 + \tilde{\lambda}_3^2, \qquad
    I_3 \equiv \det(\tilde{\mathcal{M}}) = \tilde{\lambda}_1 \tilde{\lambda}_2 \tilde{\lambda}_3
    \label{eq:I2_I3}
\end{equation}
are the two independent polynomial similarity invariants of $\tilde{\mathcal{M}}$. Because $R$ is also invariant under positive rescalings $\tilde{\mathcal{M}} \mapsto c\tilde{\mathcal{M}}$ ($c > 0$), under which $I_2 \mapsto c^2 I_2$ and $I_3 \mapsto c^3 I_3$, all scale-free spectral information is encoded in the unique dimensionless quotient $I_3 / I_2^{3/2}$.

\begin{proposition}[Algebraic characterization of the consecutive-gap ratio]
\label{prop:bijection}
Let $\mathcal{M}$ be a $3\times 3$ matrix with real invariants $I_2 = \mathrm{Tr}(\tilde{\mathcal{M}}^2)$ and $I_3 = \det(\tilde{\mathcal{M}})$. Its eigenvalues $\tilde{\lambda}_1 < \tilde{\lambda}_2 < \tilde{\lambda}_3$ are real and distinct if and only if $I_2 > 0$ and $|\chi(\tilde{\mathcal{M}})| < 1$, where
\begin{equation}
    \chi(\tilde{\mathcal{M}}) \equiv \sqrt{54}\,\frac{I_3}{I_2^{3/2}} \in (-1, 1).
    \label{eq:chi_def}
\end{equation}
In this regime, the unfolded consecutive-gap ratio $R = (\tilde{\lambda}_2 - \tilde{\lambda}_1)/(\tilde{\lambda}_3 - \tilde{\lambda}_2) \in (0,\infty)$ is uniquely determined by $\chi$ via the strictly decreasing bijection
\begin{equation}
    \chi(R) = \frac{(1 - R)(1 + 2R)(2 + R)}{2\left(1 + R + R^2\right)^{3/2}},
    \label{eq:chi_of_R}
\end{equation}
whose explicit inverse is given by
\begin{equation}
    R(\chi) = \frac{2\tan\phi}{\sqrt{3} - \tan\phi}, \qquad \phi = \frac{1}{3}\arccos(\chi) \in \left(0, \frac{\pi}{3}\right).
    \label{eq:R_of_chi}
\end{equation}
Moreover, setting 
$u \equiv R + R^2$,
the cubic discriminant and the Jacobian satisfy the exact identities
\begin{equation}
    1 - \chi^2 = \frac{27}{4}\,\frac{u^2}{(1 + u)^3}, \qquad
    \frac{\mathrm{d}\chi}{\mathrm{d}R} = -\frac{27}{4}\,\frac{u}{(1 + u)^{5/2}}.
    \label{eq:disc_jac}
\end{equation}
\end{proposition}

\begin{proof}
The cubic discriminant of Eq.~\eqref{eq:depressed_cubic} is $\Delta_3 = \prod_{i<j}(\tilde{\lambda}_j - \tilde{\lambda}_i)^2 = 4(I_2/2)^3 - 27 I_3^2 = \frac{1}{2}I_2^3(1 - \chi^2)$. For real invariants $(I_2, I_3)$, the roots are real and distinct if and only if $\Delta_3 > 0$, which requires $I_2 > 0$ (since $I_2 = \sum_k \tilde{\lambda}_k^2 > 0$ for non-degenerate real eigenvalues) and $|\chi| < 1$.

Writing $\tilde{\lambda}_1 = -\frac{s_2}{3}(2R+1)$, $\tilde{\lambda}_2 = \frac{s_2}{3}(R-1)$, and $\tilde{\lambda}_3 = \frac{s_2}{3}(R+2)$ in terms of $s_2 > 0$ and $R = s_1/s_2 > 0$, direct evaluation of Eq.~\eqref{eq:I2_I3} gives
\begin{equation}
    I_2 = \frac{2}{3}s_2^2(1 + R + R^2), \qquad
    I_3 = \frac{1}{27}s_2^3(1 - R)(1 + 2R)(2 + R).
    \label{eq:I2_I3_of_R}
\end{equation}
Substituting Eq.~\eqref{eq:I2_I3_of_R} into Eq.~\eqref{eq:chi_def} cancels $s_2^3$ and yields Eq.~\eqref{eq:chi_of_R}, with $\chi(0^+) = 1$, $\chi(1) = 0$, $\chi(\infty) = -1$, and $\chi(1/R) = -\chi(R)$.

Next, combining $\Delta_3 = [s_1 s_2 (s_1 + s_2)]^2 = s_2^6 u^2$ with $\Delta_3 = \frac{1}{2}I_2^3(1 - \chi^2) = \frac{4}{27}s_2^6(1+u)^3(1 - \chi^2)$ immediately yields the first identity in Eq.~\eqref{eq:disc_jac}. Differentiating this identity with respect to $R$
and noting from Eq.~\eqref{eq:chi_of_R} that $2\chi(1+u)^{3/2} = (1+2R)(2-u)$, we obtain
\begin{equation}
    -2\chi\frac{\mathrm{d}\chi}{\mathrm{d}R} = \frac{27}{4}\,\frac{u(2 - u)}{(1+u)^4}(1 + 2R)
    = \frac{27}{4}\,\frac{u}{(1+u)^4}\,2\chi(1+u)^{3/2},
\end{equation}
which simplifies to the second identity in Eq.~\eqref{eq:disc_jac} (and holds by continuity at $\chi = 0$, $R = 1$). Since $\mathrm{d}\chi/\mathrm{d}R < 0$ for all $R > 0$, the map $\chi: (0,\infty) \to (-1,1)$ is a strictly decreasing bijection.

Finally, substituting Vieta's trigonometric ansatz $\tilde{\lambda} = \sqrt{2I_2/3}\cos\omega$ into Eq.~\eqref{eq:depressed_cubic} and using $4\cos^3\omega - 3\cos\omega = \cos(3\omega)$ gives $\cos(3\omega) = \chi$.
Setting $\theta = \arccos(\chi) \in (0,\pi)$ and $\phi = \theta/3 \in (0,\pi/3)$, the three ordered roots are $\tilde{\lambda}_1 = \sqrt{2I_2/3}\cos(\phi + 2\pi/3) < \tilde{\lambda}_2 = \sqrt{2I_2/3}\cos(\phi + 4\pi/3) < \tilde{\lambda}_3 = \sqrt{2I_2/3}\cos\phi$. Applying sum-to-product identities yields
\begin{equation}
    R = \frac{\tilde{\lambda}_2 - \tilde{\lambda}_1}{\tilde{\lambda}_3 - \tilde{\lambda}_2}
    = \frac{\sin\phi}{\sin(\frac{\pi}{3} - \phi)} = \frac{2\tan\phi}{\sqrt{3} - \tan\phi},
\end{equation}
establishing Eq.~\eqref{eq:R_of_chi}.
\end{proof}

\begin{remark}[Folded ratio and reflection symmetry]
\label{rem:folded}
For any symmetric joint spacing distribution $P(s_1, s_2) = P(s_2, s_1)$, the unfolded ratio density obeys $P(R) = R^{-2}P(1/R)$~\cite{Atas2013,Atas2013JPA}. Because $\chi(1/R) = -\chi(R)$ and $|\mathrm{d}(1/R)/\mathrm{d}R| = R^{-2}$, this reflection symmetry translates in $\chi$-space into simple parity of the probability density: $f_\chi(-\chi) = f_\chi(\chi)$. Furthermore, the folded ratio $r = \min(R, 1/R) \in (0,1]$ is in exact bijection with $|\chi| \in [0, 1)$ via $r = R(|\chi|)$ and $|\chi| = \chi(r)$, with density $P_{\mathrm{folded}}(r) = 2P(r)$ on $(0,1]$.
\end{remark}

\subsection{Distribution of $\chi$ for Wigner--Dyson and $P_{\beta,\gamma}(r)$ ensembles}
\label{sec:beta_law}


Under the bijection~\eqref{eq:chi_of_R}, the probability density $f_\chi(\chi)$ of the cubic invariant on $(-1,1)$ is related to the unfolded consecutive-gap ratio distribution $P(R)$ on $(0,\infty)$ by $f_\chi(\chi) = P(R(\chi))\left|\mathrm{d}R/\mathrm{d}\chi\right|$. For the two-parameter surmise~\eqref{eq:P_beta_gamma} normalized on $R \in (0,\infty)$ (with $u = R + R^2 = R(1+R)$),
\begin{equation}
    P_{\beta,\gamma}(R) = (2Z_{\beta,\gamma})^{-1} \frac{u^\beta}{\left[1 + R^{2-\gamma} + (1+R)^{2-\gamma}\right]^{\frac{3\beta+2}{2-\gamma}}},
    \label{eq:P_beta_gamma_unfolded}
\end{equation}
multiplying by the Jacobian $|\mathrm{d}R/\mathrm{d}\chi| = \frac{4}{27}(1+u)^{5/2}u^{-1}$ from Eq.~\eqref{eq:disc_jac} and using the exponent identity $(1+u)^{5/2} = (1+u)^{-\frac{3}{2}(\beta-1)}(1+u)^{\frac{3\beta+2}{2}}$ separates the factor $[u^2/(1+u)^3]^{(\beta-1)/2} \propto (1-\chi^2)^{(\beta-1)/2}$ directly. In the Wigner--Dyson limit ($\gamma = 0$), the remaining $(1+u)^{\frac{3\beta+2}{2}}$ factor cancels the denominator identically.

\begin{corollary}[Symmetric Beta law for $3\times 3$ Wigner--Dyson surmises]
\label{cor:beta_law}

Under the change of variables~\eqref{eq:chi_of_R}, the $3\times 3$ Wigner--Dyson consecutive-gap ratio surmise of Atas \textit{et al.}~\cite{Atas2013,Atas2013JPA}, $P_{\beta,0}(R) \propto u^\beta/(1+u)^{1+3\beta/2}$, maps for any $\beta \ge 0$ (and analytically for $\beta > -1$) onto the symmetric Beta distribution on $(-1, 1)$, i.e., $\chi = 2B - 1$ with $B \sim \mathrm{Beta}\!\left(\frac{\beta+1}{2}, \frac{\beta+1}{2}\right)$,
\begin{equation}
    f_\chi^{(\beta,0)}(\chi) = \frac{\Gamma\!\left(\frac{\beta+2}{2}\right)}{\sqrt{\pi}\,\Gamma\!\left(\frac{\beta+1}{2}\right)} \left(1 - \chi^2\right)^{\frac{\beta - 1}{2}}, \qquad \chi \in (-1, 1),
    \label{eq:fchi_WD}
\end{equation}
where $\Gamma(\cdot)$ denotes the Gamma function.
In particular:
\begin{enumerate}
    \item For $\beta = 0$ ($\gamma = 0$), $\chi$ follows the arcsine distribution $f_\chi^{(0,0)}(\chi) = \frac{1}{\pi\sqrt{1-\chi^2}}$;
    \item For GOE ($\beta = 1$), $\chi$ is uniformly distributed on $(-1,1)$, $f_\chi^{(1,0)}(\chi) = \frac{1}{2}$;
    \item For GUE ($\beta = 2$), $\chi$ obeys the Wigner semicircle law $f_\chi^{(2,0)}(\chi) = \frac{2}{\pi}\sqrt{1-\chi^2}$;
    \item For GSE ($\beta = 4$), $f_\chi^{(4,0)}(\chi) = \frac{8}{3\pi}(1-\chi^2)^{3/2}$.
\end{enumerate}
\end{corollary}

\begin{proof}
Setting $\gamma = 0$ in Eq.~\eqref{eq:P_beta_gamma} and noting that $1 + R^2 + (1+R)^2 = 2(1+u)$, we have $P_{\beta,0}(R) \propto u^\beta (1+u)^{-(1 + 3\beta/2)}$. Multiplying by $|\mathrm{d}R/\mathrm{d}\chi| = \frac{4}{27}(1+u)^{5/2} u^{-1}$ from Eq.~\eqref{eq:disc_jac} yields
\begin{equation}
    f_\chi^{(\beta,0)}(\chi) \propto \frac{u^{\beta - 1}}{(1+u)^{\frac{3}{2}(\beta - 1)}}
    = \left[\frac{u^2}{(1+u)^3}\right]^{\frac{\beta - 1}{2}}
    = \left[\frac{4}{27}\left(1 - \chi^2\right)\right]^{\frac{\beta - 1}{2}}.
\end{equation}
Normalizing on $\chi \in (-1, 1)$ via the Euler Beta integral $\int_{-1}^1 (1-\chi^2)^{(\beta-1)/2}\,\mathrm{d}\chi = \sqrt{\pi}\,\Gamma\!\left(\frac{\beta+1}{2}\right)/\Gamma\!\left(\frac{\beta+2}{2}\right)$ yields Eq.~\eqref{eq:fchi_WD}.
\end{proof}

We note that in continuum mechanics and fluid turbulence, the dimensionless invariant $\chi(\tilde{\mathcal{M}}) = 3\sqrt{3}\,J_3/(2J_2^{3/2}) = \cos(3\theta_L)$ (with $J_2 = I_2/2$ and $J_3 = I_3$) is known as the Lode-angle invariant (or, up to sign, the Lund--Rogers strain-state parameter $s^* = -\chi$), whose uniformity on $(-1,1)$ for isotropic Gaussian random $3\times 3$ symmetric tensors ($\beta = 1$) was established in Ref.~\cite{Lund1994}. 
Corollary~\ref{cor:beta_law} connects this classical result to consecutive-gap ratio statistics in random matrix theory and extends it to arbitrary Dyson index $\beta \ge 0$---yielding in particular the Wigner semicircle law for the $3\times 3$ GUE ($\beta = 2$).


\begin{remark}[Closed-form normalization of the Atas \textit{et al.} surmises]
\label{rem:atas_norm}
Writing the normalized $3\times 3$ Wigner--Dyson surmise on $(0,\infty)$ in the canonical form of Refs.~\cite{Atas2013,Atas2013JPA}, $P_\beta(R) = Z_\beta^{-1} u^\beta / (1+u)^{1 + 3\beta/2}$ (so that $Z_\beta = 2^{2 + 3\beta/2} Z_{\beta,0}$ due to the factor of $2$ in $1 + R^2 + (1+R)^2 = 2(1+u)$ and the folding factor of $2$), equating the prefactor of $f_\chi^{(\beta,0)}(\chi)$ obtained from the Jacobian transformation with Eq.~\eqref{eq:fchi_WD} provides a direct algebraic evaluation of $Z_\beta$ for arbitrary 
$\beta \ge 0$ (and analytically down to $\beta > -1$)
without integrating over $(0,\infty)$:
\begin{equation}
    Z_\beta = \left(\frac{4}{27}\right)^{\frac{\beta+1}{2}} \frac{\sqrt{\pi}\,\Gamma\!\left(\frac{\beta+1}{2}\right)}{\Gamma\!\left(\frac{\beta+2}{2}\right)},
\end{equation}
which immediately recovers $Z_1 = 8/27$, $Z_2 = 4\pi/(81\sqrt{3})$, and $Z_4 = 4\pi/(729\sqrt{3})$~\cite{Atas2013,Atas2013JPA}.
\end{remark}


For the general two-parameter surmise~\eqref{eq:P_beta_gamma} with $\gamma < 2$, the same transformation factorizes the Wigner--Dyson Beta kernel from a smooth shape factor $\Phi_\gamma(R)$:
\begin{equation}
    f_\chi^{(\beta,\gamma)}(\chi) \propto \left(1 - \chi^2\right)^{\frac{\beta - 1}{2}} \left[\Phi_\gamma\!\left(R(\chi)\right)\right]^{\frac{3\beta + 2}{2}}, \qquad
    \Phi_\gamma(R) \equiv \frac{1 + R + R^2}{\left[1 + R^{2-\gamma} + (1 + R)^{2-\gamma}\right]^{\frac{2}{2-\gamma}}}.
    \label{eq:fchi_general}
\end{equation}
While $\Phi_\gamma(R)$ cannot be reduced to a rational algebraic function of $\chi$ for generic non-integer $2 - \gamma$, substituting $R(\chi) = \sin\phi/\sin(\frac{\pi}{3}-\phi)$ with $\phi = \frac{1}{3}\arccos(\chi)$---together with the trigonometric identities $1 + R(\chi) = \sin(\frac{\pi}{3}+\phi)/\sin(\frac{\pi}{3}-\phi)$ and $1 + R(\chi) + R(\chi)^2 = \frac{3}{4}\csc^2(\frac{\pi}{3}-\phi)$---yields an explicit, singularity-free representation in terms of $\chi \in (-1,1)$:
\begin{equation}
    \Phi_\gamma\!\left(R(\chi)\right) = \frac{3}{4\left[\sin^{2-\gamma}\!\left(\frac{\pi}{3}-\phi\right) + \sin^{2-\gamma}(\phi) + \sin^{2-\gamma}\!\left(\frac{\pi}{3}+\phi\right)\right]^{\frac{2}{2-\gamma}}}, \qquad \phi = \frac{1}{3}\arccos(\chi),
    \label{eq:Phi_trig}
\end{equation}
which manifestly satisfies the parity symmetry $\Phi_\gamma(R(-\chi)) = \Phi_\gamma(R(\chi))$ (under $\chi \mapsto -\chi$, $\phi \mapsto \frac{\pi}{3}-\phi$, which swaps the first two sine terms and leaves the third invariant via $\sin(\frac{2\pi}{3}-\phi) = \sin(\frac{\pi}{3}+\phi)$).
Equation~\eqref{eq:Phi_trig} simplifies in closed algebraic form whenever $p \equiv 2 - \gamma \in \mathbb{N}$: for $\gamma = 1$ ($p = 1$), $\Phi_1(R) = \frac{1+R+R^2}{4(1+R)^2}$ recovers the exact uncorrelated Poisson limit $(\beta,\gamma) = (0,1)$, for which $f_\chi^{(0,1)}(\chi) = \frac{4}{27}\frac{(1+R+R^2)^{5/2}}{R(1+R)^3}$; whereas for both $\gamma = 0$ ($p = 2$) and $\gamma = -2$ ($p = 4$), the identities $1 + R^2 + (1+R)^2 = 2(1+R+R^2)$ and $1 + R^4 + (1+R)^4 = 2(1+R+R^2)^2$ render $\Phi_\gamma(R)$ strictly constant ($\Phi_0 = 1/2$ and $\Phi_{-2} = 1/\sqrt{2}$), so that $f_\chi^{(\beta,-2)}(\chi)$ reduces identically to the symmetric Beta distribution~\eqref{eq:fchi_WD}.

\begin{remark}[Geometric origin of the factorization and comparison with the Corps--Rela\~no surmise]
\label{rem:corps_relano}
Geometrically, the universal Beta factor $(1-\chi^2)^{(\beta-1)/2}$ in Eq.~\eqref{eq:fchi_general} reflects the structure of the three-level Vandermonde determinant in polar coordinates $(\rho, \phi)$ on the two-dimensional traceless plane ($\rho = \sqrt{I_2}$, $\phi \in (0,\pi/3)$), where $\Delta_3^{\beta/2}\,\mathrm{d}\phi \propto \rho^{3\beta}\sin^\beta(3\phi)\,\mathrm{d}\phi \propto \rho^{3\beta}(1-\chi^2)^{(\beta-1)/2}\,\mathrm{d}\chi$. Consequently, any three-level confining weight that is $O(2)$-isotropic in the traceless plane (i.e., depends solely on $I_2$, which holds for both $p = 2$ and $p = 4$ via $s_1^2+s_2^2+(s_1+s_2)^2 = 3I_2$ and $s_1^4+s_2^4+(s_1+s_2)^4 = \frac{9}{2}I_2^2$, whereas angular anisotropy first enters at $p = 6$) collapses onto the pure symmetric Beta law~\eqref{eq:fchi_WD}. More generally, any unfolded consecutive-gap ratio distribution obeying reflection symmetry $P(R) = R^{-2}P(1/R)$ and short-range level repulsion $P(R) \propto R^\beta$ ($R \to 0$) admits the canonical decomposition $f_\chi(\chi) \propto (1-\chi^2)^{(\beta-1)/2}\,g(\chi)$, where the even function $g(\chi) = g(-\chi)$ isolates the effective angular anisotropy of the underlying three-level weight. The $\chi$-representation thus provides a unified basis for comparing distinct phenomenological consecutive-gap ratio surmises directly through their shape factors $g(\chi)$.

To illustrate this unification concretely---and to contrast our exponent-deformed ansatz~\eqref{eq:P_beta_gamma} with an alternative deformation of the three-level weight---consider the interpolating surmise of Corps and Rela\~no~\cite{Corps2020}, proposed to describe both integrability-to-chaos crossovers and large-$N$ corrections to the $3\times 3$ Wigner--Dyson limits. Written in terms of $R \in (0,\infty)$ with parameter $\gamma_{\mathrm{CR}} < 4$ (to distinguish it from $\gamma$ in Eq.~\eqref{eq:P_beta_gamma}), it reads
\begin{equation}
    P_{\mathrm{CR}}(R;\beta,\gamma_{\mathrm{CR}}) = C_{\beta,\gamma_{\mathrm{CR}}}\,\frac{(R+R^2)^\beta}{\left[(1+R)^2 - \gamma_{\mathrm{CR}} R\right]^{1 + \frac{3}{2}\beta}},
    \label{eq:P_CR}
\end{equation}
which arises upon integrating the quadratic three-level weight $s_1^\beta s_2^\beta (s_1+s_2)^\beta \exp\{-[(s_1+s_2)^2 - \gamma_{\mathrm{CR}} s_1 s_2]\}$ at fixed ratio $R = s_1/s_2$. Applying Proposition~\ref{prop:bijection} yields the exact same factorized structure as Eq.~\eqref{eq:fchi_general},
\begin{equation}
    f_\chi^{\mathrm{CR}}(\chi) \propto \left(1 - \chi^2\right)^{\frac{\beta - 1}{2}} \left[\Phi_{\gamma_{\mathrm{CR}}}^{\mathrm{CR}}\!\left(R(\chi)\right)\right]^{\frac{3\beta + 2}{2}},
    \qquad
    \Phi_{\gamma_{\mathrm{CR}}}^{\mathrm{CR}}(R) \equiv \frac{1 + R + R^2}{(1+R)^2 - \gamma_{\mathrm{CR}} R},
    \label{eq:fchi_CR}
\end{equation}
which remains valid even when $\gamma_{\mathrm{CR}} = \gamma_{\mathrm{CR}}(\beta)$ is fixed by a one-parameter entropy ansatz~\cite{Corps2020}. Introducing the centered Vieta angle $\tilde{\phi} \equiv \phi - \frac{\pi}{6} = \frac{1}{3}\arccos(\chi) - \frac{\pi}{6} \in (-\frac{\pi}{6}, \frac{\pi}{6})$, the shape factor simplifies to the manifestly even closed form
\begin{equation}
    \Phi_{\gamma_{\mathrm{CR}}}^{\mathrm{CR}}\!\left(R(\chi)\right) = \frac{3}{(2 + \gamma_{\mathrm{CR}}) + 2(1 - \gamma_{\mathrm{CR}})\cos(2\tilde{\phi})},
    \label{eq:Phi_CR_trig}
\end{equation}
which reduces to $\Phi_1^{\mathrm{CR}} = 1$ for the $3\times 3$ Wigner--Dyson surmises ($\gamma_{\mathrm{CR}} = 1$) and to $\Phi_0^{\mathrm{CR}} = \frac{3}{4}\sec^2\tilde{\phi} = 4\Phi_1(R)$ in the Poisson limit ($\beta = 0, \gamma_{\mathrm{CR}} = 0$). 
In contrast to $P_{\beta,\gamma}(r)$---where $\gamma$ deforms the homogeneity exponent $2-\gamma$ so that the underlying joint distribution of two consecutive spacings
factorizes into independent exponential spacings at $(\beta,\gamma) = (0,1)$---the parameter $\gamma_{\mathrm{CR}}$ modulates the quadratic cross-coupling between $s_1$ and $s_2$, rendering $\Phi_{\gamma_{\mathrm{CR}}}^{\mathrm{CR}}$ purely algebraic in $\chi$ for all $\gamma_{\mathrm{CR}} < 4$ (via $w \equiv R + R^{-1}$, since $1-\chi^2 = \frac{27}{4}(w+2)/(w+1)^3$ and $\Phi_{\gamma_{\mathrm{CR}}}^{\mathrm{CR}} = (w+1)/(w+2-\gamma_{\mathrm{CR}})$). In particular, sampling the input invariant $\chi$ from $f_\chi^{\mathrm{CR}}(\chi)$ [Eq.~\eqref{eq:fchi_CR}] in the correlated $3\times 3$ matrix constructions of section~\ref{sec:classes} directly generates ensembles whose exact consecutive-gap ratio distribution is Eq.~\eqref{eq:P_CR}, including its large-$N$ effective GOE ($\beta = 1, \gamma_{\mathrm{CR}} = 4/5$) and GUE ($\beta = 2, \gamma_{\mathrm{CR}} = 8/9$) benchmarks~\cite{Corps2020}.
\end{remark}

\section{Constructive classes of $3\times 3$ correlated random matrices}
\label{sec:classes}

Proposition~\ref{prop:bijection} provides an exact constructive prescription analogous to the $2\times 2$ discriminant condition of Sakhr~\cite{Sakhr2025}: any ensemble of $3\times 3$ matrices of the form
\begin{equation}
    \mathcal{M} = X\,\mathbb{I}_3 + \tilde{\mathcal{M}}(W, \chi, \bm{\xi}),
    \label{eq:general_model}
\end{equation}
where $X \in \mathbb{R}$ and $W > 0$ are arbitrary random variables independent of $\chi \sim f_\chi$ (controlling the spectral center of mass and global energy scale, respectively) and $\bm{\xi}$ denotes optional auxiliary random parameters, realizes the exact consecutive-gap ratio distribution $P(r)$ provided $\mathrm{Tr}(\tilde{\mathcal{M}}) = 0$, $I_2(\tilde{\mathcal{M}}) > 0$, and $\chi(\tilde{\mathcal{M}}) = \chi$ identically.

As a preliminary observation, one can trivially satisfy Eq.~\eqref{eq:general_model} by conjugating the diagonal matrix $\Lambda = X\,\mathbb{I}_3 + W\,\mathrm{diag}(\tilde{\lambda}_1(\chi), \tilde{\lambda}_2(\chi), \tilde{\lambda}_3(\chi))$ by a Haar-random orthogonal or unitary matrix $Q \in O(3)$ or $U(3)$, $\mathcal{M} = Q\Lambda Q^{-1}$---the direct $3\times 3$ counterpart of Comment~M4 in Ref.~\cite{Sakhr2025}. 
In the following, 
we construct three explicitly structured families of $3\times 3$ correlated random matrices whose entries are elementary functions of $\chi$ and auxiliary variables, without resorting to spectral conjugation by Haar-random rotations.
Throughout this section, we adopt the real cube-root convention $\chi^{1/3} \equiv \mathrm{sgn}(\chi)|\chi|^{1/3}$, so that $\chi^{1/3}|\chi|^{2/3} = \chi$ for all $\chi \in (-1,1)$.

\subsection{Class I: Real symmetric tridiagonal (Jacobi) matrices}
\label{sec:class_I}

Consider the real symmetric tridiagonal matrix
\begin{equation}
    \mathcal{M}_{\mathrm{tri}} = X\,\mathbb{I}_3 + W \begin{pmatrix}
        -\chi^{1/3} & \sqrt{3\left(1 - |\chi|^{2/3}\right)} & 0 \\
        \sqrt{3\left(1 - |\chi|^{2/3}\right)} & \chi^{1/3} & \sqrt{2}\,|\chi|^{1/3} \\
        0 & \sqrt{2}\,|\chi|^{1/3} & 0
    \end{pmatrix}.
    \label{eq:class_I}
\end{equation}
For the traceless part $\tilde{\mathcal{M}}_{\mathrm{tri}} = \mathcal{M}_{\mathrm{tri}} - X\,\mathbb{I}_3$, direct calculation gives
\begin{equation}
    I_2 = \mathrm{Tr}(\tilde{\mathcal{M}}_{\mathrm{tri}}^2)
    = W^2\left[|\chi|^{2/3} + |\chi|^{2/3} + 6\left(1 - |\chi|^{2/3}\right) + 4|\chi|^{2/3}\right] = 6W^2 > 0,
\end{equation}
which is strictly independent of $\chi$, and
\begin{equation}
    I_3 = \det(\tilde{\mathcal{M}}_{\mathrm{tri}}) = -(-W\chi^{1/3})\left(2W^2|\chi|^{2/3}\right) = 2W^3\chi.
\end{equation}
Consequently, $\chi(\tilde{\mathcal{M}}_{\mathrm{tri}}) = \sqrt{54}\,(2W^3\chi)/(6W^2)^{3/2} = \chi$ for all $\chi \in (-1,1)$, with no singularities at $\chi = 0$ ($R = 1$) or $|\chi| \to 1$ ($R \to 0, \infty$). 

Physically, $\mathcal{M}_{\mathrm{tri}}$ represents the single-particle Hamiltonian of an open three-site tight-binding chain with a uniform background energy $X$, antisymmetric on-site detuning $\mp W\chi^{1/3}$ on sites $1$ and $2$ relative to site $3$, and correlated nearest-neighbor hoppings $t_{12} = W\sqrt{3(1 - |\chi|^{2/3})}$ and $t_{23} = W\sqrt{2}\,|\chi|^{1/3}$. This interpretation makes the spectral behavior at both limits transparent through a simple chain-fragmentation mechanism. At $\chi = 0$ ($R = 1$), $t_{23}$ vanishes and the on-site detuning disappears, decoupling site $3$ (at energy $X$) from a symmetric $(1,2)$ dimer with levels $X \pm \sqrt{3}\,W$ to yield an equidistant spectrum. Conversely, as $\chi \to \pm 1$ ($R \to 0$ or $\infty$), the first bond breaks ($t_{12} \to 0$), isolating site $1$ at energy $X \mp W$ from an asymmetric $(2,3)$ dimer whose eigenvalues are $X \mp W$ and $X \pm 2W$. Because the two degenerate eigenstates live on orthogonal disconnected blocks, the boundary degeneracy at $|\chi| = 1$ remains diagonalizable (non-defective), in direct contrast to the exceptional-point boundary encountered in the non-Hermitian ensembles of section~\ref{sec:class_III}.

In the classical Dumitriu--Edelman tridiagonal $\beta$-ensembles~\cite{Dumitriu2002}, the matrix elements are independent chi-distributed and Gaussian random variables. By contrast, $\mathcal{M}_{\mathrm{tri}}$ achieves exact $3\times 3$ Wigner--Dyson and crossover consecutive-gap ratio statistics through algebraic correlations among its entries controlled by the single invariant $\chi$. In particular, the $3\times 3$ GOE consecutive-gap ratio distribution is generated directly from a bounded uniform variable, $\chi \sim \mathrm{Uniform}(-1,1)$, without any Gaussian randomness.

\subsection{Class II: Hermitian three-site rings with random magnetic flux}
\label{sec:class_II}

Next, consider the Hermitian Hamiltonian of a three-site tight-binding ring threaded by a synthetic magnetic flux via the Peierls substitution~\cite{Peierls1933},
\begin{equation}
    \mathcal{M}_{\mathrm{ring}} = X\,\mathbb{I}_3 + W \begin{pmatrix}
        0 & e^{i\phi_1} & e^{-i\phi_3} \\
        e^{-i\phi_1} & 0 & e^{i\phi_2} \\
        e^{i\phi_3} & e^{-i\phi_2} & 0
    \end{pmatrix},
    \label{eq:class_II}
\end{equation}
where $\phi_1, \phi_2, \phi_3 \in \mathbb{R}$ are Peierls phases and $\Phi \equiv \phi_1 + \phi_2 + \phi_3$ is the gauge-invariant total magnetic flux piercing the triangular plaquette~\cite{Koch2010,Roushan2017}. Evaluating the invariants of $\tilde{\mathcal{M}}_{\mathrm{ring}}$ yields
\begin{equation}
    I_2 = 6W^2, \qquad
    I_3 = W^3\left(e^{i\Phi} + e^{-i\Phi}\right) = 2W^3\cos\Phi,
\end{equation}
and therefore
\begin{equation}
    \chi(\tilde{\mathcal{M}}_{\mathrm{ring}}) = \cos\Phi.
    \label{eq:chi_flux}
\end{equation}
Thus, for $\Phi \in (0,\pi)$, the entire consecutive-gap ratio statistics of the ring is governed solely by the probability density $f_\Phi(\Phi) = f_\chi(\cos\Phi)\sin\Phi$ of the total magnetic flux:
\begin{equation}
    f_\Phi^{(\beta,0)}(\Phi) = \frac{\Gamma\!\left(\frac{\beta+2}{2}\right)}{\sqrt{\pi}\,\Gamma\!\left(\frac{\beta+1}{2}\right)} \sin^\beta\Phi, \qquad \Phi \in (0,\pi),
    \label{eq:flux_density}
\end{equation}
which yields a uniform flux $f_\Phi^{(0,0)}(\Phi) = 1/\pi$ for $\beta = 0$, $f_\Phi^{(1,0)}(\Phi) = \frac{1}{2}\sin\Phi$ for GOE, and $f_\Phi^{(2,0)}(\Phi) = \frac{2}{\pi}\sin^2\Phi$ for GUE. For the general surmise $P_{\beta,\gamma}(r)$, one simply samples $\chi \sim f_\chi^{(\beta,\gamma)}$, sets $\Phi = \arccos(\chi)$, and chooses two individual phases $\phi_1, \phi_2 \sim \mathrm{Uniform}(0,2\pi)$ independently, fixing $\phi_3 = \Phi - \phi_1 - \phi_2$. This gauge freedom destroys full correlation among individual off-diagonal entries while preserving $\chi(\tilde{\mathcal{M}}_{\mathrm{ring}}) = \chi$ identically.

Physically, $\mathcal{M}_{\mathrm{ring}}$ is the single-particle tight-binding Hamiltonian of a closed three-site Aharonov--Bohm ring with uniform on-site energy $X$, uniform hopping amplitude $W$, and gauge-invariant magnetic flux $\Phi$. In the symmetric gauge ($\phi_1 = \phi_2 = \phi_3 = \Phi/3$), its eigenvalues follow the Bloch dispersion $\lambda_m = X + 2W\cos[(\Phi + 2\pi m)/3]$ ($m = 0, 1, 2$), giving a direct physical meaning to the Vieta angle $\phi = \Phi/3$. Under time reversal ($\Phi \mapsto -\Phi \bmod 2\pi$), symmetry is restored precisely at the endpoints $\Phi = 0$ ($\chi = +1$) and $\Phi = \pi$ ($\chi = -1$), where time-reversal and cyclic $C_3$ symmetries enforce a non-defective degeneracy between the counter-propagating chiral modes ($R \to 0$ and $R \to \infty$, respectively). At the midpoint $\Phi = \pi/2$ ($\chi = 0$), these modes split symmetrically around $X$, yielding an equidistant spectrum ($R = 1$).

Although any flux $\Phi \in (0, \pi)$ breaks time-reversal symmetry, $\mathcal{M}_{\mathrm{ring}}$ does not automatically produce GUE ($\beta = 2$) statistics. In standard Hermitian random-matrix ensembles, $\beta = 2$ reflects the codimension $3$ of level degeneracies when all complex entries vary independently. Here, by contrast, the uniform-amplitude constraint restricts the spectral shape to a single degree of freedom $\Phi$, with linear splitting near the boundaries ($R \approx \frac{2}{3\sqrt{3}}\Phi$ as $\Phi \to 0^+$, and $1/R \approx \frac{2}{3\sqrt{3}}(\pi - \Phi)$ as $\Phi \to \pi^-$). Consequently, the short-range repulsion exponent is dictated entirely by the boundary scaling of the flux density, $f_\Phi(\Phi) \propto \Phi^\beta$ near $\Phi = 0$ (and $(\pi - \Phi)^\beta$ near $\Phi = \pi$). A uniform flux therefore produces $\beta = 0$ despite broken time-reversal symmetry, whereas appropriately weighted flux distributions realize GUE ($\beta = 2$), GOE ($\beta = 1$), or intermediate Poisson-to-GOE crossovers $P_{\beta,\gamma}(r)$ within the same time-reversal-breaking family.

\subsection{Class III: Real asymmetric and complex non-Hermitian ensembles with real spectra}
\label{sec:class_III}

As emphasized in the $2\times 2$ setting by Sakhr~\cite{Sakhr2025} and in studies of pseudo-Hermitian and asymmetric random matrices~\cite{Ahmed2003,Grossmann2007,Mostafazadeh2002,Kumar2017}, neither symmetry nor Hermiticity is required for a matrix to possess real eigenvalues with Wigner--Dyson or intermediate spectral statistics. To construct genuinely non-symmetric and non-Hermitian $3\times 3$ ensembles, consider the zero-diagonal cyclic family
\begin{equation}
    \mathcal{M}_{\mathrm{cyc}} = X\,\mathbb{I}_3 + W \begin{pmatrix}
        0 & a & b \\
        c & 0 & d \\
        e & f & 0
    \end{pmatrix},
    \label{eq:class_III_general}
\end{equation}
for which $I_2 = 2W^2(ac + be + df)$ and $I_3 = W^3(ade + bcf)$. Imposing $I_2 = 6W^2$ and $\chi(\tilde{\mathcal{M}}_{\mathrm{cyc}}) = \chi \in (-1,1)$ reduces to the underdetermined polynomial system
\begin{equation}
    ac + be + df = 3, \qquad ade + bcf = 2\chi.
    \label{eq:cyclic_system}
\end{equation}
Note that under any diagonal similarity transformation $\tilde{\mathcal{M}}_{\mathrm{cyc}} \mapsto D\tilde{\mathcal{M}}_{\mathrm{cyc}}D^{-1}$ with $D = \mathrm{diag}(h_1, 1, h_2)$ ($h_1, h_2 \in \mathbb{C}\setminus\{0\}$), the pairwise bond products $(ac, be, df)$ and the directed cycle weights $(ade, bcf)$ remain strictly invariant. Because any Hermitian matrix of the form~\eqref{eq:class_III_general} necessarily satisfies $ac, be, df \in \mathbb{R}_{\ge 0}$ and $bcf = (ade)^*$ (while any symmetric matrix satisfies $ade = bcf$), any solution of Eq.~\eqref{eq:cyclic_system} violating $ac, be, df \in \mathbb{R}_{\ge 0}$ or $bcf = (ade)^*$ is \emph{irreducibly} non-Hermitian under diagonal rescaling---that is, it cannot be mapped to a Hermitian matrix by a diagonal similarity transformation. Three explicit, singularity-free sub-classes are obtained as follows:

\paragraph{Sub-class III-A (Real asymmetric / non-reciprocal).}
Motivated by non-reciprocal Hatano--Nelson hopping models~\cite{Hatano1996} and real asymmetric ensembles~\cite{Grossmann2007}, let $\alpha_1, \alpha_2 > 0$ be auxiliary parameters (or independent positive random variables) satisfying $\delta \equiv \alpha_1 + \alpha_2 - 3 > 0$. Setting $a = \alpha_1$, $c = d = 1$, $f = \alpha_2$, and
\begin{equation}
    b(\chi) = \frac{\chi + \sqrt{\chi^2 + \alpha_1\alpha_2\delta}}{\alpha_2} > 0, \qquad
    e(\chi) = \frac{\chi - \sqrt{\chi^2 + \alpha_1\alpha_2\delta}}{\alpha_1} < 0,
    \label{eq:class_IIIA}
\end{equation}
we denote the resulting traceless matrix by $\tilde{\mathcal{M}}_{\mathrm{ra}}$. We also confirm $b(\chi)e(\chi) = -\delta$, so $ac + be + df = \alpha_1 - \delta + \alpha_2 = 3$ and $ade + bcf = \alpha_1 e(\chi) + \alpha_2 b(\chi) = 2\chi$. Because $be = -\delta < 0$ and $ade < 0 < bcf$, $\mathcal{M}_{\mathrm{ra}}$ is genuinely non-reciprocal and cannot be symmetrized by any real diagonal similarity transformation.

\paragraph{Sub-class III-B (Complex symmetric, $\mathcal{PT}$-symmetric).}
Complex symmetric random matrices ($\mathcal{M}^\top = \mathcal{M}$, $\mathcal{M}^\dagger \neq \mathcal{M}$) arise naturally in time-reversal-invariant open and dissipative wave systems~\cite{Jaiswal2019,Akemann2022} and were highlighted in dimension $N = 2$ in Ref.~\cite{Sakhr2025}. Imposing transpose symmetry ($c = a$, $e = b$, $f = d$) without Hermiticity reduces Eq.~\eqref{eq:cyclic_system} to $a^2 + b^2 + d^2 = 3$ and $abd = \chi$ (denoting the resulting traceless matrix by $\tilde{\mathcal{M}}_{\mathrm{cs}}$). For any auxiliary parameter (or random variable) $\kappa \in (0, 2/3)$, define the strictly positive real functions
\begin{equation}
    x(\chi, \kappa) = \frac{1}{2}\sqrt{\frac{2}{\kappa} + 3 - \kappa^2\chi^2}, \qquad
    y(\chi, \kappa) = \frac{1}{2}\sqrt{\frac{2}{\kappa} - 3 + \kappa^2\chi^2},
    \label{eq:class_IIIB_xy}
\end{equation}
and set $a = c = x + iy$, $b = e = x - iy$, and $d = f = \kappa\chi$. Since $x^2 + y^2 = 1/\kappa$ and $x^2 - y^2 = (3 - \kappa^2\chi^2)/2$, Eq.~\eqref{eq:cyclic_system} holds identically. 
The condition $\kappa \in (0, 2/3)$ guarantees $2/\kappa > 3 > \kappa^2\chi^2$ for all $\chi \in (-1, 1)$, so that both $x > 0$ and $y > 0$ throughout $(-1, 1)$; consequently, $ac = (x + iy)^2 \notin \mathbb{R}$, ensuring that $\tilde{\mathcal{M}}_{\mathrm{cs}}$ remains strictly complex symmetric and irreducibly non-Hermitian even at $\chi = 0$. Moreover, letting $\mathcal{P}_{ij}$ denote the $3\times 3$ permutation matrix exchanging sites $i$ and $j$ 
(so that $\mathcal{P}_{23}$ acts as a discrete spatial-reflection operator $\mathcal{P}$ swapping sites $2 \leftrightarrow 3$ while leaving site $1$ fixed), 
$\tilde{\mathcal{M}}_{\mathrm{cs}}$ satisfies the exact parity-time ($\mathcal{PT}$) symmetry relation $\mathcal{P}_{23}\tilde{\mathcal{M}}_{\mathrm{cs}}\mathcal{P}_{23} = \tilde{\mathcal{M}}_{\mathrm{cs}}^*$ (with time reversal $\mathcal{T}$ represented by complex conjugation in the site basis). The reality of the spectrum for $|\chi| < 1$ therefore corresponds to the unbroken $\mathcal{PT}$-symmetric phase~\cite{Bender1998}.

\paragraph{Sub-class III-C (General complex non-Hermitian and non-symmetric).}
For any auxiliary real variable $\eta \in \mathbb{R}\setminus\{0\}$, define the phase
\begin{equation}
    \psi(\chi, \eta) = \arctan(\eta) + \arccos\!\left(\frac{\chi}{\sqrt{1 + \eta^2}}\right),
    \label{eq:class_IIIC_psi}
\end{equation}
which is smooth and real-valued on $|\chi| \le 1$ since $\sqrt{1+\eta^2} > 1$, and set
\begin{equation}
    \tilde{\mathcal{M}}_{\mathrm{nh}} = W
    \begin{pmatrix}
        0 & 1 + i\eta & e^{i\psi} \\
        1 & 0 & 1 \\
        e^{-i\psi} & 1 - i\eta & 0
    \end{pmatrix}.
    \label{eq:class_IIIC}
\end{equation}
Writing $1 \pm i\eta = \sqrt{1+\eta^2}\,e^{\pm i\arctan(\eta)}$, direct inspection gives $ac + be + df = (1+i\eta) + 1 + (1-i\eta) = 3$ and $ade + bcf = (1+i\eta)e^{-i\psi} + (1-i\eta)e^{i\psi} = 2\sqrt{1+\eta^2}\cos[\psi - \arctan(\eta)] = 2\chi$.
Because the invariant bond product $ac = 1 + i\eta \notin \mathbb{R}$ (whereas every Hermitian matrix has $\mathcal{M}_{12}\mathcal{M}_{21} = |\mathcal{M}_{12}|^2 \ge 0$), this ensemble is neither Hermitian nor symmetric, nor diagonally similar to any Hermitian or real matrix. 
Conjugating further by $D = \mathrm{diag}(h_1, 1, h_2)$ with independent complex random variables $h_1, h_2 \in \mathbb{C}\setminus\{0\}$ (playing a role analogous to the auxiliary random function $h(T)$ in Ref.~\cite{Sakhr2025}) leaves $I_2$, $I_3$, and $\chi$ unchanged while rendering all six off-diagonal entries distinct (yet algebraically correlated) non-constant random variables. Whenever $h_2 \neq h_1^*$ (in particular, for $|h_1| \neq |h_2|$), this similarity transformation also breaks the residual $\mathcal{PT}$ symmetry $\mathcal{P}_{13}\tilde{\mathcal{M}}_{\mathrm{nh}}\mathcal{P}_{13} = \tilde{\mathcal{M}}_{\mathrm{nh}}^*$, leaving only the generic pseudo-Hermiticity guaranteed for diagonalizable matrices with real spectra~\cite{Mostafazadeh2002}.

\subsection{Boundary degeneracies
}
\label{sec:ep2}

A geometric distinction separates the Hermitian Classes~I and~II from the non-Hermitian Class~III at the spectral boundaries $\chi = \pm 1$ ($R \to 0$ or $R \to \infty$), where $\Delta_3 = 0$ and two eigenvalues coalesce at $\tilde{\lambda}_0 = \mp W$~\cite{Berry2004,Heiss2012}:
\begin{itemize}
    \item \emph{Hermitian Classes~I and~II (conventional degeneracies):} By the spectral theorem, $\tilde{\mathcal{M}} \pm W\mathbb{I}_3$ remains diagonalizable with geometric multiplicity $2$, i.e., $\mathrm{rank}(\tilde{\mathcal{M}} \pm W\mathbb{I}_3) = 1$. For instance, in Class~II at $\Phi = 0$ ($\chi = 1$), every entry of $\tilde{\mathcal{M}}_{\mathrm{ring}} + W\mathbb{I}_3$ equals $W$.
    \item \emph{Non-Hermitian Class~III (second-order exceptional points):} In all three sub-classes III-A, III-B, and III-C, at least one $2\times 2$ minor of $\tilde{\mathcal{M}} \pm W\mathbb{I}_3$ is strictly non-zero: in III-C, the leading $2\times 2$ determinant is 
    $-i\eta W^2 \neq 0$;
    in III-B, it is $W^2[1 - (x+iy)^2]$ with imaginary part $-2xyW^2 \neq 0$; and in III-A, the minors $W^2(1 - \alpha_1)$ and $W^2(1 - \alpha_2)$ cannot vanish simultaneously since $\alpha_1 + \alpha_2 > 3$. Hence $\mathrm{rank}(\tilde{\mathcal{M}} \pm W\mathbb{I}_3) = 2$, the geometric multiplicity drops to $1$, and both boundaries $\chi = \pm 1$ are genuine defective 
    second-order exceptional
    branch points~\cite{Heiss2012}. Moreover, analytical continuation into $|\chi| > 1$ (valid for all $|\chi| > 1$ in III-A, $1 < |\chi| < \sqrt{2/\kappa^3 + 3/\kappa^2}$ in III-B, and $1 < |\chi| < \sqrt{1+\eta^2}$ in III-C) yields $\Delta_3 < 0$, corresponding to spontaneous $\mathcal{PT}$-symmetry breaking into one real eigenvalue and one complex-conjugate pair~\cite{Bender1998,ElGanainy2018}.
\end{itemize}

\section{Numerical verification}
\label{sec:numerics}

To verify all analytical results numerically, we generate $N = 10^6$ independent $3\times 3$ matrix realizations for each ensemble and diagonalize them directly without spectral unfolding. 
Following the constructive paradigm of Ref.~\cite{Sakhr2025}---and in contrast to forward spectral analyses where $(\beta,\gamma)$ are fitted to a fixed Hamiltonian---the matrix classes in section~\ref{sec:classes} act as algebraic templates parameterized by the input invariant $\chi$. Specifying a target pair $(\beta,\gamma)$ upfront fixes the sampling law $f_\chi^{(\beta,\gamma)}(\chi)$ of the correlated matrix entries, so that the same matrix family (e.g., Class~III-B) generates distinct ensembles---such as GSE at $(4,0)$ or a Poisson--GOE crossover at $(0.5,0.5)$---whose numerical eigenvalues are then tested directly against the prescribed target $P_{\beta,\gamma}(r)$ with no free fitting parameters.

In all runs, the auxiliary shift and scale variables are drawn independently as $X \sim \mathcal{N}(0, 4)$ and $W = W_0 + 0.25$ with $W_0 \sim \mathrm{Rayleigh}(1.5)$. The internal parameters of Class~III are randomized across realizations: $\alpha_1, \alpha_2 \sim \mathrm{Uniform}(2.0, 3.5)$ in Class~III-A; $\kappa \sim \mathrm{Uniform}(0.2, 0.6)$ in Class~III-B; and $\eta = \pm\eta_0$ with $\eta_0 \sim \mathrm{Uniform}(0.5, 2.5)$ together with diagonal similarity factors $h_1, h_2 = \rho_{1,2} e^{i\vartheta_{1,2}}$ ($\rho_{1,2} \sim \mathrm{Uniform}(0.5, 2.0)$, $\vartheta_{1,2} \sim \mathrm{Uniform}(0, 2\pi)$) in Class~III-C. 
For the Wigner--Dyson family ($\gamma = 0$), $\chi$ is sampled analytically via $\chi = 2B - 1$ 
where $B$ follows a symmetric beta distribution, as described in Corollary~\ref{cor:beta_law}.
For crossover ensembles with intermediate parameter pairs $(\beta,\gamma)$ and $\gamma\neq 0$, the CDF $F_{\beta,\gamma}(r)$ does not admit an inverse expressible in elementary functions. 
The exception is the Poisson case $(\beta,\gamma)=(0,1)$, for which $F_{0,1}(r)=2r/(1+r)$ admits an elementary closed-form inverse; we therefore tabulate $F_{\beta,\gamma}(r)$ on $r \in [0,1]$ to machine precision via piecewise $8$-point Gauss--Legendre quadrature in the desingularized coordinate $t = \sqrt{r}$ (which removes the derivative singularity of $r^\beta$ as $r \to 0^+$ for $0 < \beta < 1$), invert $F_{\beta,\gamma}(r) = U$ for $U \sim \mathrm{Uniform}(0,1)$, and map $\chi = \pm\chi(r)$ with equiprobable signs. Once $(X, W, \chi)$ are drawn, all $N = 10^6$ matrices 
for a specific class are constructed and numerically diagonalized identically, with no free fitting parameters. 

\begin{table}[ht]
\caption{Numerical validation of the correlated $3\times 3$ random-matrix classes over $N = 10^6$ realizations per ensemble, comparing empirical mean consecutive-gap ratios $\langle r \rangle_{\mathrm{num}}$, exact values $\langle r \rangle_{\mathrm{th}}$, Kolmogorov--Smirnov statistics $D_{\mathrm{KS}}$ ($p$-values; all exceed the Bonferroni threshold $0.05/9 = 0.0056$), and maximum imaginary eigenvalue parts $\max|\mathrm{Im}\,\lambda|$. Across all nine ensembles, histogram mean-squared deviations ($100$ bins) remain at the finite-sample shot-noise floor ($\mathrm{MSD} \sim 10^{-4}$) and invariant reconstruction errors remain at machine precision ($\max|\Delta\chi| < 10^{-14}$).}
\label{tab:numerical_validation}
\centering
\begin{tabular}{@{}llcccc@{}}
\hline
Target $(\beta,\gamma)$ & Matrix class & $\langle r \rangle_{\mathrm{num}}$ & $\langle r \rangle_{\mathrm{th}}$ & $D_{\mathrm{KS}}$ ($p$) & $\max|\mathrm{Im}\,\lambda|$ \\
\hline
Poisson $(0.00,1.00)$ & Class III-A & $0.38549$ & $0.38629$ & $1.58\times 10^{-3}$ ($0.014$) & $0$ \\
GOE $(1.00,0.00)$     & Class I     & $0.53533$ & $0.53590$ & $1.59\times 10^{-3}$ ($0.013$) & $0$ \\
GUE $(2.00,0.00)$     & Class II    & $0.60274$ & $0.60266$ & $8.25\times 10^{-4}$ ($0.503$) & $0$ \\
GSE $(4.00,0.00)$     & Class III-B & $0.67587$ & $0.67617$ & $1.02\times 10^{-3}$ ($0.247$) & $2.4\times 10^{-14}$ \\
P--GOE $(0.75,0.25)$  & Class II    & $0.50798$ & $0.50831$ & $1.40\times 10^{-3}$ ($0.039$) & $0$ \\
P--GOE $(0.50,0.50)$  & Class III-B & $0.47501$ & $0.47504$ & $6.64\times 10^{-4}$ ($0.769$) & $2.4\times 10^{-12}$ \\
P--GOE $(0.30,0.70)$  & Class III-C & $0.44322$ & $0.44350$ & $8.22\times 10^{-4}$ ($0.508$) & $5.3\times 10^{-10}$ \\
P--GUE $(1.50,0.30)$  & Class III-C & $0.56771$ & $0.56748$ & $1.03\times 10^{-3}$ ($0.236$) & $3.4\times 10^{-13}$ \\
Arcsine $(0.00,0.00)$ & Class III-C & $0.40854$ & $0.40855$ & $8.91\times 10^{-4}$ ($0.405$) & $4.0\times 10^{-9}$ \\
\hline
\end{tabular}
\end{table}

Table~\ref{tab:numerical_validation} summarizes the quantitative agreement across all nine ensembles. In every case, the empirical mean $\langle r \rangle_{\mathrm{num}}$ agrees with the theoretical prediction $\langle r \rangle_{\mathrm{th}}$ to within sampling uncertainty, and all Kolmogorov--Smirnov $p$-values pass the family-wise Bonferroni criterion ($p > 0.05/9 \approx 0.0056$). Across all $9 \times 10^6$ realized matrices, the reconstructed cubic invariant matches the prescribed input $\chi$ to machine precision ($\max|\Delta\chi| < 10^{-14}$), while the $100$-bin histogram mean-squared deviations remain at the finite-sample shot-noise level ($\mathrm{MSD} \sim 10^{-4}$).
A singular-value audit of $\tilde{\mathcal{M}}_{\mathrm{norm}} \pm \mathbb{I}_3$ (normalized to $I_2 = 6$) at both boundaries $\chi = \pm 1$ confirms our geometric classification in section~\ref{sec:ep2}: Classes~I and~II exhibit a single non-zero singular value equal to $3$ and two machine-zero singular values ($\sim 10^{-16}$), yielding $\mathrm{rank} = 1$ 
(conventional degeneracies), whereas all three sub-classes III-A, III-B, and III-C exhibit two $\mathcal{O}(1)$ singular values and a single machine-zero singular value ($\sim 10^{-16}$), confirming $\mathrm{rank} = 2$ (defective 
second-order exceptional
branch points).
Because every matrix family in section~\ref{sec:classes} realizes any prescribed target density $f_\chi(\chi)$, the target--class pairings in table~\ref{tab:numerical_validation} are representative rather than exclusive. They are chosen to test all five constructions across both classical limits and intermediate crossovers. We also deliberately include symmetry-mismatched pairings, such as a time-reversal-breaking Class~II ring realizing a Poisson--GOE crossover, or non-Hermitian Class~III ensembles realizing Poisson, GSE, and crossover statistics.


\begin{figure}[t]
    \centering
    \includegraphics[width=0.78\textwidth]{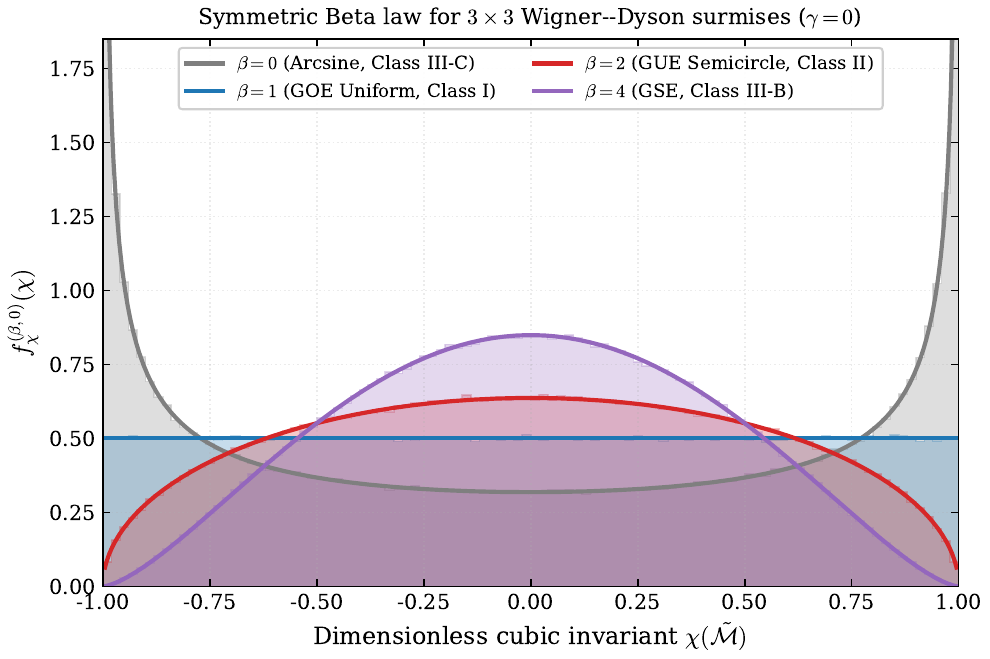}
    \caption{Calibration of the reconstructed dimensionless cubic invariant $\chi(\tilde{\mathcal{M}}) = \sqrt{54}\,\det(\tilde{\mathcal{M}})/[\mathrm{Tr}(\tilde{\mathcal{M}}^2)]^{3/2}$ over $N = 10^6$ realizations (shaded histograms) compared with the exact symmetric Beta distribution $f_\chi^{(\beta,0)}(\chi)$ [Eq.~\eqref{eq:fchi_WD}, solid curves] across four distinct matrix families at $\gamma = 0$: $\beta = 0$ (arcsine law, Class~III-C), $\beta = 1$ (GOE uniform law, Class~I), $\beta = 2$ (GUE semicircle law, Class~II), and $\beta = 4$ (GSE, Class~III-B).}
    \label{fig:cubic_invariant}
\end{figure}

To visualize how the algebraic constructions operate in $\chi$-space before turning to the eigenvalue statistics, figure~\ref{fig:cubic_invariant} serves as a direct calibration and consistency check of the reconstructed invariant $\chi(\tilde{\mathcal{M}})$ across the four $\gamma = 0$ canonical regimes---arcsine, GOE, GUE, and GSE ($\beta = 0, 1, 2, 4$)---evaluated on four distinct matrix families (Classes~III-C, I, II, and III-B, respectively). Despite the independent fluctuations of $X$, $W$, and the auxiliary parameters in each class, all four empirical histograms coincide with the symmetric Beta laws~\eqref{eq:fchi_WD}.
Visually, figure~\ref{fig:cubic_invariant} highlights how increasing $\beta$ progressively depletes probability mass from the degeneracy boundaries $|\chi| \to 1$ toward the equidistant center $\chi = 0$---
evolving from the U-shaped arcsine density diverging as $(1-\chi^2)^{-1/2}$ at $\chi \to \pm 1$ ($\beta = 0$), through the flat uniform density of GOE ($\beta = 1$) and the Wigner semicircle of GUE ($\beta = 2$), to the centrally peaked GSE profile ($\beta = 4$).

\begin{figure}[t]
    \centering
    \includegraphics[width=0.96\textwidth]{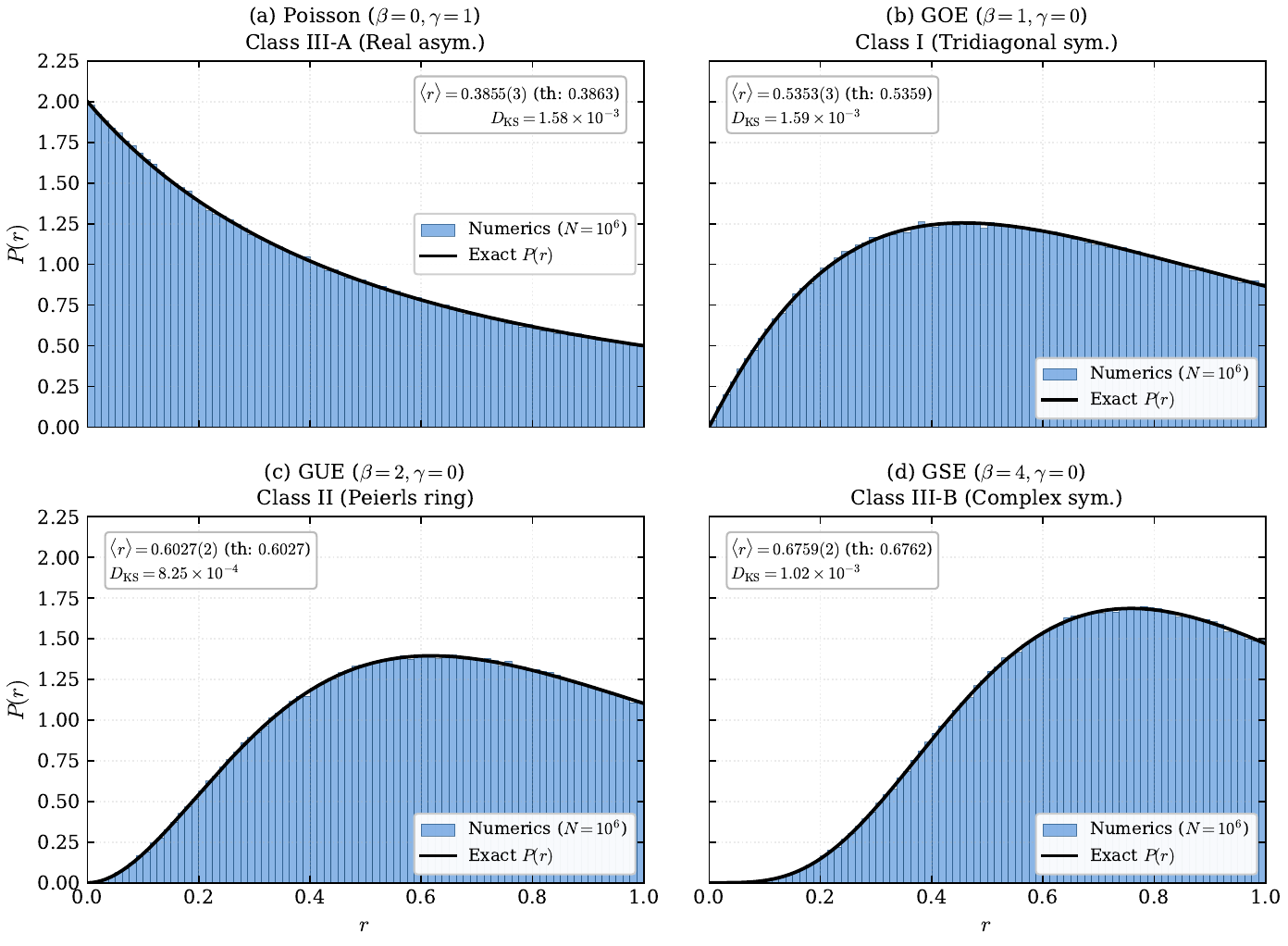}
    \caption{Folded consecutive consecutive-gap ratio distributions $P(r)$ obtained from $N = 10^6$ realizations across distinct correlated $3\times 3$ random-matrix classes (histograms) compared with the exact analytical predictions (solid black curves): (a) uncorrelated Poisson statistics ($\beta=0, \gamma=1$) via real asymmetric Class~III-A; (b) $3\times 3$ GOE ($\beta=1, \gamma=0$) via tridiagonal symmetric Class~I; (c) $3\times 3$ GUE ($\beta=2, \gamma=0$) via Hermitian Peierls ring Class~II; and (d) $3\times 3$ GSE ($\beta=4, \gamma=0$) via complex symmetric Class~III-B. Insets report the empirical mean ratio $\langle r \rangle$ (with $1\sigma$ statistical uncertainty in parentheses), the exact theoretical value, and the Kolmogorov--Smirnov distance $D_{\mathrm{KS}}$.}
    \label{fig:classical_limits}
\end{figure}

Figure~\ref{fig:classical_limits} presents the resulting unfolding-free consecutive-gap ratio distributions $P(r)$ obtained by direct numerical diagonalization for the four classical $3\times 3$ benchmark limits---Poisson, GOE, GUE, and GSE---showing exact agreement between the empirical histograms and the corresponding analytical surmises across all panels. Beyond quantitative validation, the four panels directly illustrate how, within these correlated $3\times 3$ matrix constructions, the symmetry class of individual matrices decouples from the resulting consecutive-gap ratio statistics: (a) the uncorrelated Poisson profile with finite level clustering $P(0) = 2$ is generated by real asymmetric non-Hermitian matrices (Class~III-A); (b) the linear short-range repulsion $P(r) \propto r$ of the $3\times 3$ GOE surmise emerges from the open tridiagonal chain of Class~I driven purely by a bounded uniform variable without Gaussian randomness; (c) the quadratic repulsion $P(r) \propto r^2$ of the $3\times 3$ GUE surmise is reproduced by the Aharonov--Bohm ring of Class~II through the flux weighting $f_\Phi(\Phi) = \frac{2}{\pi}\sin^2\Phi$; and (d) the quartic repulsion $P(r) \propto r^4$ of the $3\times 3$ GSE surmise is realized by complex symmetric $\mathcal{PT}$-symmetric matrices (Class~III-B) without any quaternionic structure.

\begin{figure}[t]
    \centering
    \includegraphics[width=0.96\textwidth]{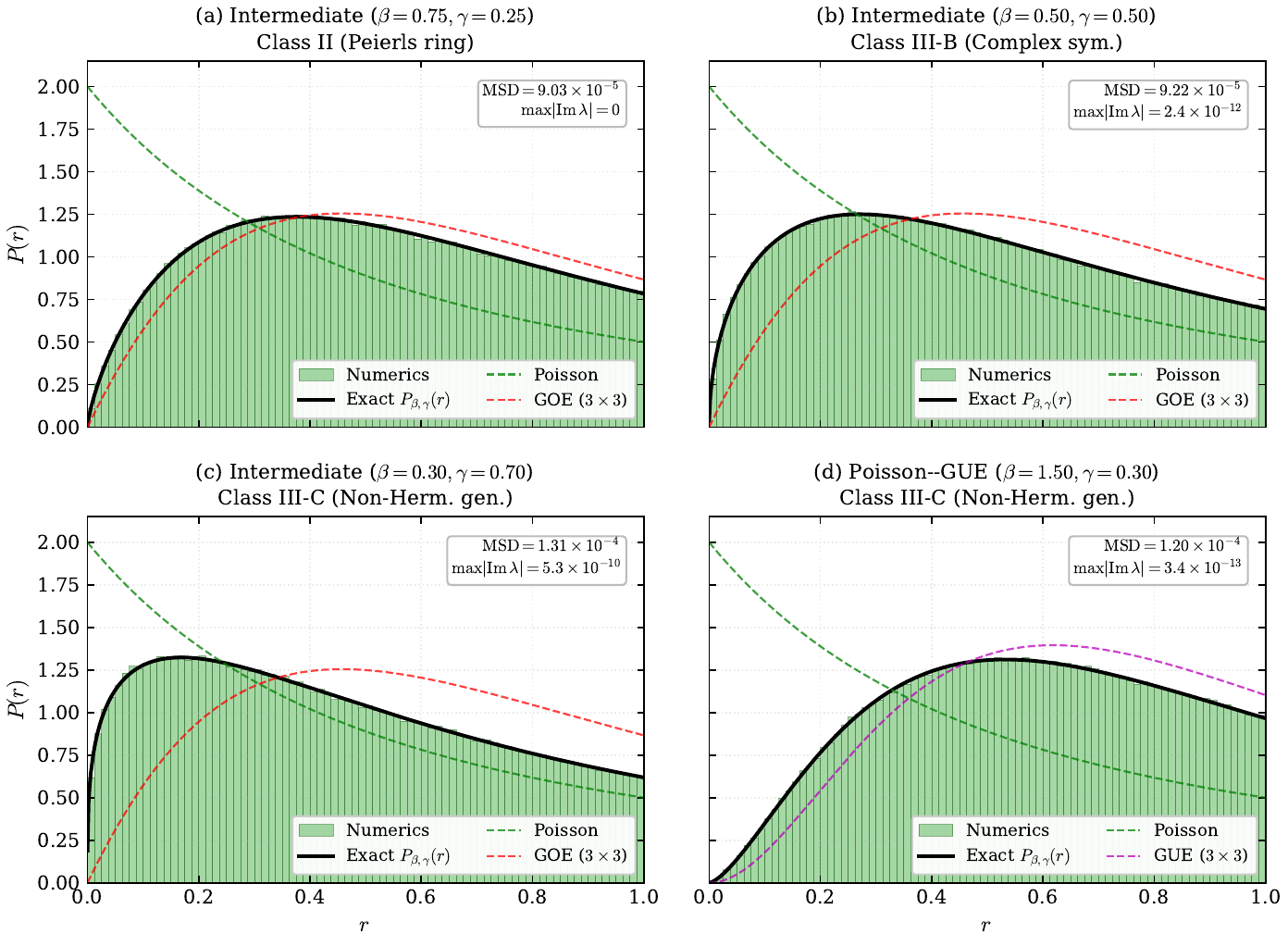}
    \caption{Numerical verification of the two-parameter interpolating surmise $P_{\beta,\gamma}(r)$ over $N = 10^6$ realizations across intermediate crossovers: (a) $(\beta,\gamma) = (0.75, 0.25)$ in Class~II; (b) $(\beta,\gamma) = (0.50, 0.50)$ in Class~III-B; (c) $(\beta,\gamma) = (0.30, 0.70)$ in Class~III-C; and (d) Poisson-to-GUE crossover $(\beta,\gamma) = (1.50, 0.30)$ in Class~III-C. Solid black curves denote the exact target surmise $P_{\beta,\gamma}(r)$, while dashed curves show the Poisson (green), $3\times 3$ GOE (red), and $3\times 3$ GUE (magenta) benchmarks. Insets display the $100$-bin histogram mean-squared deviation ($\mathrm{MSD}$) and the maximum spurious imaginary eigenvalue part $\max|\mathrm{Im}\,\lambda|$.}
    \label{fig:intermediate_surmise}
\end{figure}

Going beyond the pure symmetric Beta kernel ($\gamma = 0$), figure~\ref{fig:intermediate_surmise} confirms that the same matrix families realize arbitrary intermediate crossovers of the two-parameter surmise $P_{\beta,\gamma}(r)$ with no loss of accuracy. Panels~(a)--(c) trace the Poisson-to-GOE crossover as $(\beta, \gamma)$ moves from $(0.75, 0.25)$ through $(0.50, 0.50)$ to $(0.30, 0.70)$, capturing both the continuous flattening of the short-range repulsion $P(r) \propto r^\beta$ and the progressive shift of the spectral peak toward $r = 0$ (accompanied by the decrease in $\langle r \rangle$ from $0.508$ to $0.444$). Panel~(d) further validates the unitary crossover regime at $(\beta, \gamma) = (1.50, 0.30)$, where superlinear repulsion ($r^{3/2}$) coexists with a deformed shape factor $\Phi_\gamma$. Notably, these examples again pair each target law with a symmetry-mismatched matrix structure: panel~(a) realizes an orthogonal Poisson-to-GOE crossover inside the time-reversal-breaking Aharonov--Bohm ring (Class~II), while panels~(b)--(d) realize intermediate crossovers inside non-Hermitian complex ensembles (Class~III-B and the $\mathcal{PT}$-broken Class~III-C).

\begin{figure}[ht]
    \centering
    \includegraphics[width=0.72\textwidth]{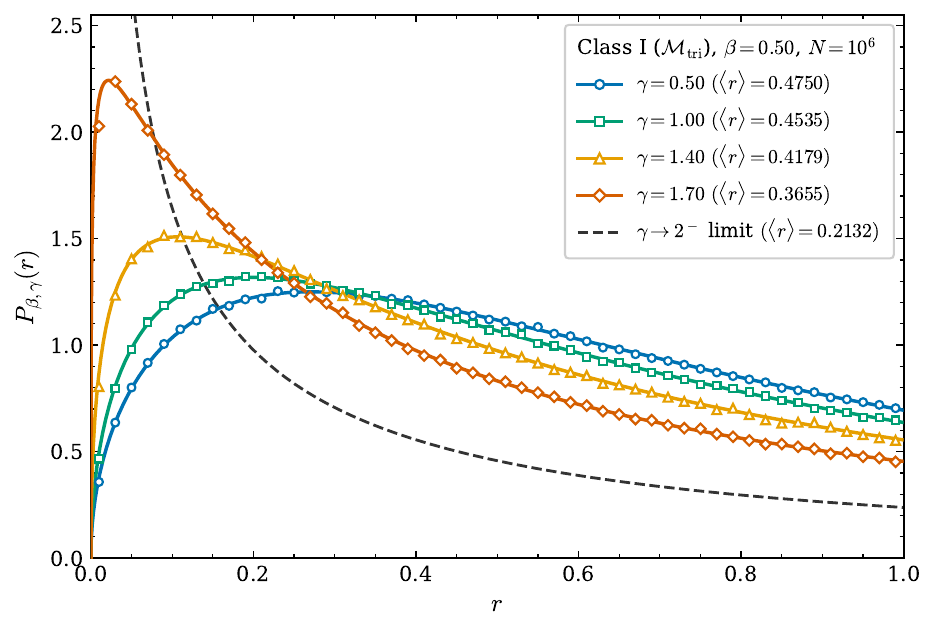}
    \caption{Validation of the correlated $3\times 3$ real symmetric tridiagonal ensemble (Class~I, $\mathcal{M}_{\mathrm{tri}}$) across the sub-exponential deformation regime $1 < \gamma < 2$ at fixed $\beta = 0.50$. Open symbols show $50$-bin empirical histograms obtained by direct numerical diagonalization of $N = 10^6$ realizations per ensemble---using the same auxiliary shift and scale protocol as table~\ref{tab:numerical_validation} ($X \sim \mathcal{N}(0,4)$ and $W = W_0 + 0.25$ with $W_0 \sim \mathrm{Rayleigh}(1.5)$)---for $\gamma = 0.50, 1.00, 1.40,$ and $1.70$, while solid curves denote the exact analytical distributions $P_{0.5,\gamma}(r)$ [Eq.~\eqref{eq:P_beta_gamma}]; theoretical means $\langle r \rangle$ are quoted in the legend. As $\gamma$ increases beyond $1$, the spectral peak compresses sharply toward $r = 0$ while maintaining $P(0) = 0$, driving $\langle r \rangle$ below the uncorrelated Poisson value ($\langle r \rangle_{\mathrm{POI}} \approx 0.3863$) at $\gamma = 1.70$. The dark dashed curve displays the exact $\beta$-independent limiting density $P_{2^-}(r) = Z_{2^-}^{-1}[r(1+r)]^{-2/3}$ ($\langle r \rangle_{2^-} \approx 0.2132$) approached as $\gamma \to 2^-$.}
    \label{fig:gamma_gt_1}
\end{figure}

To test the constructive framework across the full admissible deformation range $\gamma < 2$---including the sub-exponential sector $1 < \gamma < 2$, which also arises in finite-size many-body crossovers---figure~\ref{fig:gamma_gt_1} extends the $\beta = 0.50$ slice from figure~\ref{fig:intermediate_surmise}(b) into $\gamma = 1.00, 1.40,$ and $1.70$ using the real symmetric tridiagonal chain of Class~I ($\mathcal{M}_{\mathrm{tri}}$, $N = 10^6$ realizations per ensemble) under the same shift-and-scale protocol as table~\ref{tab:numerical_validation}. All four empirical distributions reproduce the exact $P_{0.5,\gamma}(r)$ profiles with no loss of accuracy: the empirical means agree with the analytical values within sampling uncertainty ($\langle r \rangle_{\mathrm{num}} = 0.47478,\, 0.45338,\, 0.41753,$ and $0.36531$ versus $\langle r \rangle_{\mathrm{th}} = 0.47504,\, 0.45352,\, 0.41795,$ and $0.36550$), all Kolmogorov--Smirnov tests pass well above both the individual and Bonferroni thresholds ($D_{\mathrm{KS}} \le 1.26 \times 10^{-3}$, $p \ge 0.082$), the $100$-bin histogram deviations remain at the finite-sample floor ($\mathrm{MSD} \le 1.06 \times 10^{-4}$), and the reconstructed cubic invariant matches the prescribed input to machine precision ($\max|\Delta\chi| \le 5.2 \times 10^{-15}$). Physically, increasing $\gamma$ above $1$ preserves short-range level repulsion [$P_{0.5,\gamma}(0) = 0$] while compressing the bulk peak sharply toward $r = 0$, driving $\langle r \rangle$ below the uncorrelated Poisson benchmark ($\langle r \rangle_{\mathrm{POI}} \approx 0.3863$) already at $\gamma = 1.70$. In the limit $\gamma \to 2^-$ ($p = 2 - \gamma \to 0^+$), the geometric-mean identity $\lim_{p\to 0^+}[(1 + r^p + (1+r)^p)/3]^{1/p} = [r(1+r)]^{1/3}$ cancels the $\beta$-dependent factors identically, collapsing $P_{\beta,\gamma}(r)$ onto the $\beta$-independent universal envelope $P_{2^-}(r) = Z_{2^-}^{-1}[r(1+r)]^{-2/3}$ ($\langle r \rangle_{2^-} \approx 0.2132$, dashed curve), whose $\chi$-representation corresponds exactly to the symmetric Beta law of Corollary~\ref{cor:beta_law} at $\beta_{\mathrm{eff}} = -2/3$.

The residual imaginary parts $\max|\mathrm{Im}\,\lambda|$ reported for the complex Class~III ensembles in table~\ref{tab:numerical_validation} exhibit a systematic five-decade increase as $\beta$ decreases from $4$ ($2.4 \times 10^{-14}$) to $0$ ($4.0 \times 10^{-9}$). This trend connects directly to the boundary behavior seen in figure~\ref{fig:cubic_invariant} and provides a quantitative numerical signature of the second-order exceptional-point boundary at $|\chi| = 1$: near a square-root branch point where $\Delta_3 \propto 1 - |\chi| \propto r^2$, double-precision round-off errors $\epsilon_{\mathrm{mach}} \approx 2.2 \times 10^{-16}$ in complex matrix entries induce spurious imaginary splittings scaling as $|\mathrm{Im}\,\lambda| \sim \epsilon_{\mathrm{mach}}/r_{\min} \sim \epsilon_{\mathrm{mach}}\,N^{1/(\beta+1)}$, governed by the smallest sampled consecutive-gap ratio $r_{\min}$~\cite{Sakhr2025,Heiss2012}. As $\beta$ decreases, more realizations approach $|\chi| \to 1$ (most dramatically for the arcsine divergence at $\beta = 0$), reducing $r_{\min}$ and amplifying the numerical sensitivity near the exceptional-point boundary while leaving all real eigenvalues and ratio statistics unaffected.

\section{Discussion and outlook}
\label{sec:discussion}

We have shown that the algebraic inverse-spectrum strategy introduced by Sakhr~\cite{Sakhr2025} for $2\times 2$ level spacings admits a natural, exact generalization to $3\times 3$ matrices for consecutive-gap ratios. By replacing the $2\times 2$ discriminant condition with the dimensionless cubic invariant constraint $\chi(\tilde{\mathcal{M}}) = \chi$, we established an exact bijection between $R = s_1/s_2$ and $\chi \in (-1,1)$, uncovered the symmetric Beta law governing the $3\times 3$ Wigner--Dyson surmises (with GOE corresponding to a uniform invariant and GUE to the Wigner semicircle), and constructed explicit real symmetric, Hermitian flux-threaded, and non-Hermitian matrix ensembles realizing both the classical $3\times 3$ limits (Poisson and Wigner--Dyson surmises) and the two-parameter interpolating surmise $P_{\beta,\gamma}(r)$.

From a conceptual standpoint, our results show that in dimension $N = 3$, statistical independence of matrix entries, Gaussianity, and Hermiticity are not necessary to reproduce the classical $3\times 3$ Wigner--Dyson consecutive-gap ratio surmises, and that relaxing them via a single invariant constraint allows one to realize smooth Poisson-to-Wigner--Dyson crossovers exactly.
At the same time, two structural limitations should be noted transparently: as an inverse spectral construction in fixed dimension $N = 3$, the present framework does not constitute a microscopic many-body derivation of $P_{\beta,\gamma}(r)$, nor does it extend directly to the thermodynamic limit $N \to \infty$, where higher-order invariants $I_4, \dots, I_N$ govern multi-level correlations.

Several promising extensions follow from this formalism. First, in the $\mathcal{PT}$-broken regime $|\chi| > 1$ of Class~III (where $\Delta_3 < 0$ produces one real eigenvalue and a complex-conjugate pair), the same algebraic parameterization can be used to engineer $3\times 3$ non-Hermitian ensembles with prescribed complex spacing-ratio distributions~\cite{Sa2020}. Second, higher-order non-overlapping consecutive-gap ratios $r^{(k)}$ in $(2k+1)\times(2k+1)$ matrices~\cite{Tekur2018} can be addressed via analogous dimensionless combinations of trace invariants. Finally, the flux-modulated ring of Class~II~\cite{Koch2010,Roushan2017} and the $\mathcal{PT}$-symmetric cyclic graphs of Class~III offer minimal, analytically tractable models for coupled three-mode photonic cavities and non-Hermitian tight-binding trimers with tunable spectral statistics~\cite{ElGanainy2018,Ashida2020}.


\bibliographystyle{apsrev4-2}
\bibliography{references}

\end{document}